# Continues representation in coupled wave theory of structured waveguides

**M.I.Ayzatsky**[1]

National Science Center “Kharkiv Institute of Physics and Technology” (NSC KIPT), 61108, Kharkiv, Ukraine

This paper presents a new generalization of coupled-mode theory for structured waveguides. In the case of non-periodic structured waveguides, difficulties arise in applying the existing coupled mode theory to their description. The problem is to adequately modify the periodic eigenvectors to describe electromagnetic fields in an inhomogeneous waveguide. The fundamental idea of continuous-representation methods (establishing a correspondence between a discrete set and a functional space) was utilized to introduce a new class of basis functions based on the set of eigenmodes of a periodic waveguide. This made it possible to construct a system of coupled equations and take into account not only the inhomogeneity of the waveguide, but also to include the current load in the description of electromagnetic fields in structured waveguides. A single-mode approximation when the fields are represented as a sum of two components, one of which is associated with the right travelling eigen wave and the second with the left was investigated. The results of an analysis of the accuracy that can be achieved using the new basis functions in the single-mode approximation for inhomogeneous accelerating structures developed at the NSC KIPT are also presented. Numerical analysis showed that the single mode approximation is a good approach for describing structured waveguides with large gradients of geometrical parameters. The single wave approximation, where the fields are represented as a single component associated with the right travelling eigenwave, yields poorer accuracy.

## 1. INTRODUCTION

Electromagnetic fields in waveguides with constant cross-sections can be represented as the sums of the basis vector functions multiplied by some coefficients (amplitudes). Each of these basis functions satisfies certain conditions at the waveguide boundary (eigen functions representation [1,2,3]). In this case the amplitudes can be determined by solving the simple first-order differential equations. The same is true for the waveguides whose cross-section vary continuously and slowly along the z-axis. In this case the eigen functions of the homogeneous waveguides with some modifications (introducing additional z-dependences) are used as the basis functions. However, in this case the required boundary conditions can be satisfied only for the entire field. This leads to the infinitive system of coupled differential equations for amplitudes (coupled mode theory, see, e.g., [4,5,6]). Coupled mode theory is a generalization of the eigen functions approach.

There is a wide class of waveguides whose cross-section changes rapidly, even sharply, along the z-axis. Examples include disk-loaded waveguides, chains of coupled resonators and waveguides with regular loading with drift tubes, pins, and other inserts. Such waveguides, composed of similar (but not always identical) cells, are often called structured waveguides. They play an important role in many applications, such as accelerators and high-frequency passive and active devices. Their use in devices with electron beams, in comparison to passive devices, has a number of distinctive features. First, the TH modes with a large longitudinal component of the electric field were used. Second, in accelerators and high-frequency electronic devices, the spatial distribution of longitudinal electromagnetic fields (particularly their phases) over the structure plays a decisive role.

The electromagnetic properties of the structed waveguides can be calculated using computer codes that discretize Maxwell's equations. However, for long tapered waveguides, these methods requires the solution of extremely large algebraic equations. This is numerically difficult (or even impossible). The presence of electron beams and the need to use a self-consistent approach further complicate this task.

Thus, to calculate the fields in the entire structure with realistic dimensions, it is necessary to use (at least at the initial stage) non-grid-oriented methods Two approximate approaches are mainly used: a coupled cavity model [7,8,9,10,11,12,13,14,15,16,17]] and a smooth waveguide approximation [18,19,20,21,22,23]. While the first approach has a mathematical basis, the second approach, which is based on the use of homogenized parameters, that is, spatially averaged quantities, lacks a mathematical basis and relies on a physical justification (the law of conservation of energy). Nevertheless, these models have proven useful in practice and, when combined with the skills of the developer, have yielded good results.

The mode matching technique based on a precise formulation has also been used to calculate the characteristics of non-periodic structures [24,25,26,27,28,29]. This method has problems in the case of a complex waveguide geometry and when considering external currents.

The accuracy of the above-mentioned methods is questionable. There are areas where knowledge of accuracy is particularly important, for example, in the study of emittance and energy spread, which can be achieved in current and future colliders and free-electron lasers.

To represent the fields in periodic structured waveguides we can use methods that were developed for the waveguides with constant cross-sections. Electromagnetic fields in the periodic structured waveguides can be effectively described using an electrodynamic approach based on the field expansion in left and right travelling waves which constitute a complete orthogonal set of vector functions.

[1] E-mail: mykola.aizatsky@gmail.com, aizatsky@kipt.kharkov.ua

However, in the case of non-periodic structured waveguides, difficulties arise when applying the developed approaches of coupled-mode theory. The problem lies in adequately modifying the periodic eigenvector functions to describe the fields of non-periodic structured waveguides. We know a single work where an approximate approach was proposed for a dielectric non-periodic structured waveguide [30].

Recently, continuous representation methods that map discreet data to their corresponding smooth functions have begun to attract widespread attention (see, for example, [31,32,33]). These methods are powerful tools in the field of information storage and processing. We used the fundamental idea of these methods (establishing a correspondence between a discrete set and a function space) to introduce a new class of basis functions. This allows us to construct a system of coupled equations and consider not only the waveguide’s inhomogeneity but also the current load in the description of electromagnetic fields in the structured waveguides. Some preliminary results were presented in preprints [34,35,36].

## 2. MODIFIED EIGEN VECTOR FUNCTIONS AND FIELD REPRESENTAITON

Let us consider an axisymmetric structured waveguide with perfect metal wall. We will assume that all quantities have a time variation given by $\exp(-i\omega t)$.

A structured waveguide consists of similar cells, which we will numerate with the index $k$. In many cases the geometry of an individual cell is completely determined by a finite set of geometrical parameters $g_{n,k}, \; n = 1,...,N$. The values of the geometrical parameters in different cells can vary. For example, for a disk-loaded waveguide (DLW), which is shown in Figure 1(a), we have four geometrical parameters: $g_{1,k} = a_k$ - the radius of the aperture, $g_{2,k} = t_k$ - the thickness of the disk, $g_{3,k} = b_k$ - the radius of the cylindrical segment, and $g_{4,k} = d_k$ - the distance between disks.

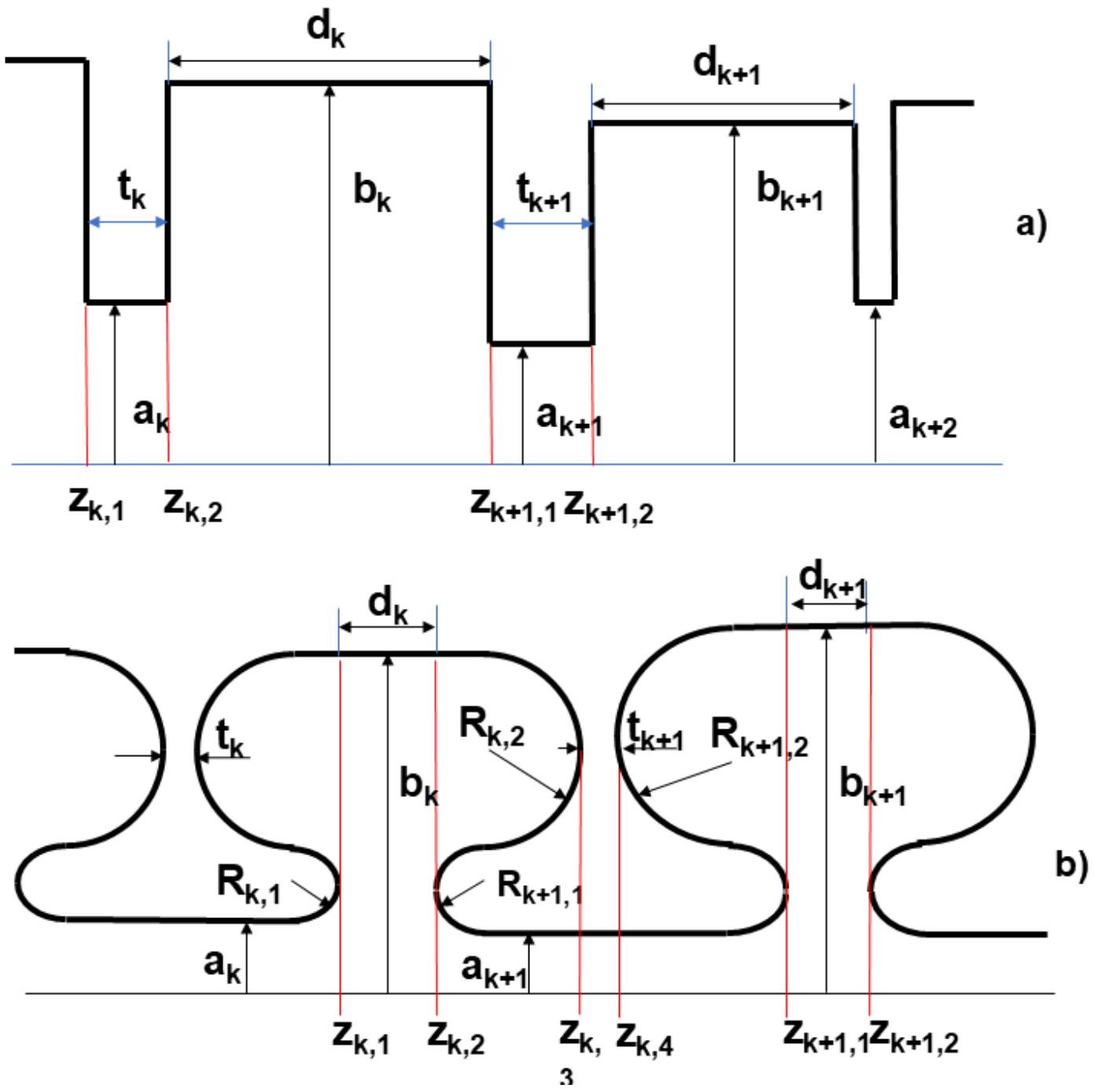

*Figure 1 Geometry of the structured waveguides*

For more complicated structured waveguide, which is shown in Figure 1(b) we have five geometrical parameters: $g_{1,k} = R_{1,k}$ – the radius of curvature of the disk nose, $g_{2,k} = R_{2,k}$ - the radius of curvature of the inner cell, $g_{3,k} = t_k$ - the thickness of the “disk”, $g_{4,k} = d_k$ – the length of the cylindrical segment and $g_{5,k} = b_k$ - its radius. It is convenient to introduce the sixth auxiliary parameter, namely $g_{6,k} = a_k = b_k - 2(R_{1,k} + R_{2,k})$.

We will associate a set of similar ($n$=const) geometric parameters $g_{n,k}$ with a certain function $g_n^{(z)}(z)$, which we will call a geometric function. This is defined as follows. On those intervals of coordinate $z$ where the geometric parameter $g_{n,k}$ defines the boundary geometry ($L_{n,k}^{(s)} < z < L_{n,k}^{(e)}$) the geometric function $g_n^{(z)}(z)$ is constant and equal to $g_{n,k}$. On those intervals of coordinate $z$ ,where $g_{n,k}$ does not define the boundary geometry ($L_{n,k}^{(e)} < z < L_{n,k+1}^{(s)}$) the function $g_n^{(z)}(z)$ is arbitrary, but must satisfy certain conditions. For example, for the waveguide shown in Figure 1(a) $L_{1,k}^{(s)} = z_{2,k}$, $L_{1,k}^{(e)} = z_{2,k+1}$ ($g_{1,k} = a_k$), for the waveguide shown in Figure 1(b) $L_{2,k}^{(s)} = z_{3,k}$, $L_{2,k}^{(e)} = z_{4,k}$ ($g_{2,k} = R_{2,k}$). The conditions are that the function $g_n^{(z)}(z)$ and several of its derivatives must be continuous.

Therefore, the function $g_n^{(z)}(z)$ can be written as

$$g_n^{(z)}(z) = \begin{cases} ............. & \\ g_{n,k}, & L_{n,k}^{(s)} < z < L_{n,k}^{(e)}, \\ f_n(g_{n,k} \to g_{n,k+1}), & L_{n,k}^{(e)} < z < L_{n,k+1}^{(s)}, \\ g_{n,k+1}, & L_{n,k+1}^{(s)} < z < L_{n,k+1}^{(e)}, \\ ............ & \end{cases} \tag{1}$$

where $f_n(g_{n,k} \to g_{n,k+1})$ are the functions of $z$ that ensure a smooth transition of the parameter $g_n$ from the value $g_{n,k}$ to the value $g_{n,k+1}$.

To ensure the continuity of the function $g_m^{(z)}(z)$ and $M$ its derivatives at points $z = L_{n,k}^{(s)}$ and $z = L_{n,k}^{(e)}$ we can use a polynomial of degree (2 $M$ +1), which results in M derivatives being equal to zero at both ends of the interval. For $M = 3$ we get:

$$f_n(g_{n,k} \to g_{n,k+1}) = g_{n,k} - \left(g_{n,k} - g_{n,k+1}\right)\left\{10\frac{\tilde{z}^3}{\Delta_{n,k}^3} - 15\frac{\tilde{z}^4}{\Delta_{n,k}^4} + 6\frac{\tilde{z}^5}{\Delta_{n,k}^5}\right\}, \; L_{n,k}^{(e)} < z < L_{n,k+1}^{(s)}, \tag{2}$$

where $\Delta_{n,k} = L_{n,k+1}^{(s)} - L_{n,k}^{(e)}$, $\tilde{z} = z - L_{n,k}^{(e)}$.

For $M = 1$ we get:

$$f_n(g_{n,k} \to g_{n,k+1}) = g_{n,k} - \left(g_{n,k} - g_{n,k+1}\right)\left\{3\frac{\tilde{z}^2}{\Delta_{n,k}^2} - 2\frac{\tilde{z}^3}{\Delta_{n,k}^3}\right\}, \; L_{n,k}^{(e)} < z < L_{n,k+1}^{(s)}, . \tag{3}$$

This last transition results in the first derivative being zero at both the ends of the interval. In the definitions of the geometric functions, unless otherwise noted, we have used fifth-degree polynomial transitions (2).

Thus, for a structured waveguide whose cell geometry is completely determined by a finite set of parameters, we introduced a finite set of geometric functions.

## 2.1 Modified eigen vector functions

For a structured waveguide, we can introduce into consideration the basis waveguide under which we will understand a periodically structured waveguide with the same set of geometric parameters. The electromagnetic fields in the basis waveguide are described by Maxwell's equations with periodic boundary conditions on the metal surface. In the absence of currents, the Maxwell’s equations have eigen solutions $\left(\vec{E}_s, \vec{H}_s\right) = \left(\vec{E}_s^{(e)}, \vec{H}_s^{(e)}\right)\exp\left(\gamma_s z\right)$ and $\gamma_{-s} = -\gamma_s$. Eigen vectors $\left(\vec{E}_s^{(e)}, \vec{H}_s^{(e)}\right)$ are the solutions of such equations

$$\begin{aligned} rot\,\vec{E}_s^{(e)} + \gamma_s\left[\vec{e}_z \vec{E}_s^{(e)}\right] &= i\,\omega\mu_0 \vec{H}_s^{(e)}, \\ rot\,\vec{H}_s^{(e)} + \gamma_s\left[\vec{e}_z \vec{H}_s^{(e)}\right] &= -i\,\omega\varepsilon\varepsilon_0 \vec{E}_s^{(e)}, \end{aligned} \tag{4}$$

with the periodic boundary conditions on the metallic surface of the boundary

$$\vec{E}_{s,\tau}^{(e)} = 0, \;\; \vec{H}_{s,\perp}^{(e)} = 0. \tag{5}$$

Eigen vectors satisfy the orthogonality condition

$$\int\limits_{S_\perp(z)} \left\{\left[\vec{E}_s^{(e)} \vec{H}_{-s'}^{(e)}\right] - \left[\vec{E}_{-s'}^{(e)} \vec{H}_s^{(e)}\right]\right\} \vec{e}_z dS = \begin{cases} 0, & s \neq s', \\ sign(s) N_s, & s = s', \end{cases} \tag{6}$$

where $S_\perp(z)$ is any cross-section of the waveguide. $S_\perp(z)$ and $\left(\vec{E}_s^{(e)}, \vec{H}_s^{(e)}\right)$ are the periodic functions of the $z$ coordinate.

If the boundary of the periodic waveguide is fully determined by the finite set of the geometrical parameters, then the eigen solutions $\left(\vec{E}_s^{(e)}, \vec{H}_s^{(e)}\right)$ and propagation constant $\gamma_s$ will depend on the values of these parameters and we can write $\vec{E}_s^{(e)} = \vec{E}_s^{(e)}\left(\vec{r}_\perp, z, g_1, ..., g_N\right)$, $\vec{H}_s^{(e)} = \vec{H}_s^{(e)}\left(\vec{r}_\perp, z, g_1, ..., g_N\right)$, $\gamma_{\pm s} = \gamma_{\pm s}(g_1, ..., g_N)$.

We can introduce new vector functions $\vec{E}_s^{(e,z)} = \vec{E}_s^{(e)}\left(\vec{r}_\perp, z, g_1^{(z)}(z), ..., g_N^{(z)}(z)\right) \equiv \vec{E}_s^{(e)}\left(\vec{r}_\perp, z, \left\{g_n^{(z)}(z)\right\}\right)$, $\vec{H}_s^{(e,z)} = \vec{H}_s^{(e)}\left(\vec{r}_\perp, z, \left\{g_n^{(z)}(z)\right\}\right)$, where the constant values $g_n$ we formally change on the geometrical functions $g_n^{(z)}(z)$ of waveguide under consideration. We also can introduce new functions $\gamma_s^{(z)} = \gamma_s\left(\left\{g_n^{(z)}(z)\right\}\right)$ and $S_\perp^{(z)}\left(z,\left\{g_n^{(z)}(z)\right\}\right)$. It should be noted that $S_\perp^{(z)}\left(z,\left\{g_n^{(z)}(z)\right\}\right) = S_\perp(z)$ where $S_\perp(z)$ is a cross-section of a waveguide under consideration.

New vector functions $\vec{E}_s^{(e,z)}, \vec{H}_s^{(e,z)}$ satisfy the boundary conditions and the orthogonality conditions

$$\int_{S_\perp^{(z)}} \left\{\left[\vec{E}_s^{(e,z)} \vec{H}_{-s'}^{(e,z)}\right] - \left[\vec{E}_{-s'}^{(e,z)} \vec{H}_s^{(e,z)}\right]\right\} \vec{e}_z dS = \begin{cases} 0, & s \neq s', \\ sign(s) N_s^{(e,z)}\left(\left\{g_n^{(z)}(z)\right\}\right), & s = s'. \end{cases} \tag{7}$$

The new vector functions $\vec{E}_s^{(e,z)}, \vec{H}_s^{(e,z)}$ are not the solutions to Maxwell’s equations. Indeed, as

$$, \qquad \frac{\partial \vec{E}_s^{(e,z)}}{\partial z} = \frac{\partial \vec{E}_{s,g}^{(e,z)}}{\partial z} + \sum_n \frac{\partial \vec{E}_s^{(e,z)}}{\partial g_n^{(z)}} \frac{d g_n^{(z)}}{dz}, \tag{8}$$

where $\vec{E}_{s,g}^{(e,z)} = \vec{E}_s^{(e,z)}\left(\vec{r}, g_n^{(z)} = const\right)$, then we can get that

$$\begin{aligned} rot\, \vec{E}_s^{(e,z)} &= i\,\omega\mu_0 \vec{H}_s^{(e,z)} - \gamma_s^{(z)}\left[\vec{e}_z \vec{E}_s^{(e,z)}\right] + \vec{E}_s^{(\nabla)}, \\ rot\, \vec{H}_s^{(e,z)} &= -i\,\omega\varepsilon\varepsilon_0 \vec{E}_s^{(e,z)} - \gamma_s^{(z)}\left[\vec{e}_z \vec{H}_s^{(e,z)}\right] + \vec{H}_s^{(\nabla)}. \end{aligned}, \tag{9}$$

The system (9) differs from the system (4), which is valid for a homogeneous waveguide, by the presence of additional members

$$\begin{aligned} \vec{E}_s^{(\nabla)} &= \sum_n \left[\vec{e}_z \frac{\partial \vec{E}_s^{(e,z)}}{\partial g_n^{(z)}}\right] \frac{d g_n^{(z)}}{dz}, \\ \vec{H}_s^{(\nabla)} &= \sum_n \left[\vec{e}_z \frac{\partial \vec{H}_s^{(e,z)}}{\partial g_i}\right] \frac{d g_n^{(z)}}{dz}. \end{aligned} \tag{10}$$

From (10) it follows that $g_n^{(z)}(z)$ must be continues functions together with their derivatives.

The sets of eigen solutions $\vec{E}_s^{(e)}, \vec{H}_s^{(e)}$ are complete. We can expect that the sets $\vec{E}_s^{(e,z)}, \vec{H}_s^{(e,z)}$ are complete, too. As they are orthogonal, we can used them as the basis functions in representation of the fields in structured waveguides. We will consider $\vec{E}_k^{(e,z)}$ as dimensionless vector, the vector $\vec{H}_k^{(e,z)}$ has a dimension $[\vec{H}_k^{(e,z)}] = \Omega^{-1}$.

## 2.2 Field representation

The behavior of electromagnetic field is governed by Maxwell’s equations

$$rot\, \vec{E} = i\,\omega\mu_0 \vec{H}, \tag{11}$$

$$rot\, \vec{H} = -i\,\omega\varepsilon_0\varepsilon \vec{E} + \vec{j}. \tag{12}$$

We look for a solution to equations (11) and (12) in the form of such a series

$$\vec{H} = \sum_{s=-\infty}^{\infty} C_s \vec{H}_s^{(e,z)}. \tag{13}$$

Using the vector relation

$$rot\left(C_s \vec{H}_s^{(e,z)}\right) = \frac{dC_s}{d\,z}\left[\vec{e}_z \vec{H}_s^{(e,z)}\right] + C_s\left(-i\,\omega\varepsilon\varepsilon_0 \vec{E}_s^{(e,z)} - \gamma_s^{(z)}\left[\vec{e}_z \vec{H}_s^{(e,z)}\right] + \vec{H}_s^{(\nabla)}\right) \tag{14}$$

and differentiating the series (13) term by term[2], we obtain from (12)

$$\vec{E} = -\frac{1}{i\,\omega\varepsilon_0\varepsilon} rot\, \vec{H} + \frac{\vec{j}}{i\,\omega\varepsilon_0\varepsilon} = \sum_s C_s \vec{E}_s^{(e,z)} + \frac{\vec{j}}{i\,\omega\varepsilon_0\varepsilon} - \frac{1}{i\,\omega\varepsilon_0\varepsilon} \sum_s \left\{\left(\frac{dC_s}{d\,z} - \gamma_s^{(z)} C_s\right)\left[\vec{e}_z \vec{H}_s^{(e,z)}\right] + \vec{H}_s^{(\nabla)} C_s\right\}. \tag{15}$$

Suppose that

$$\sum_s \left\{\left(\frac{dC_s}{d\,z} - \gamma_s^{(z)} C_s\right)\left[\vec{e}_z \vec{H}_s^{(e,z)}\right] + \vec{H}_s^{(\nabla)} C_s\right\} = \vec{j}_\perp, \tag{16}$$

where $\vec{j} = \vec{j}_l + \vec{j}_\perp$.Then (15) takes the form

$$\vec{E} = \sum_s C_s \vec{E}_s^{(e,z)} + \frac{\vec{j}_l}{i\,\omega\varepsilon_0\varepsilon} \tag{17}$$

We cannot use the full current $\vec{j}$ in (16) because the sum does not have the longitudinal component.

Substituting (17) and (13) into the equation (11) yields

---

[2] We can do this as the functions $\vec{E}_s^{(e,z)}, \vec{H}_s^{(e,z)}$ satisfy the “true” boundary conditions and the sums (13) and (17) converges to the correct value at the boundary. It is not true for the most coupled mode approaches [4,5,6] which led to the need to use only transverse vector functions as basis functions.

$$\sum_{s>0}\left\{\left(\frac{dC_s}{d z}-\gamma_s^{(z)}C_s\right)\left[\vec{e}_z\vec{E}_s^{(e,z)}\right]+\vec{E}_s^{(\nabla)}C_s\right\}=-\frac{1}{i\omega\varepsilon_0\varepsilon}rot\,\vec{j}_l \tag{18}$$

Multiplying (16) by $\vec{E}_{-s'}^{(e,z)}$ and (18) by $\vec{H}_{-s'}^{(e,z)}$, adding the resulting equations and integrating the result over the cross-section, we get

$$N_s^{(e,z)}\left(\frac{dC_s}{d z}-\gamma_s^{(z)}C_{s'}\right)=\int\limits_{S_\perp^{(z)}(z)}\left\{\vec{j}_\perp\vec{E}_{-s}^{(e,z)}-\frac{1}{i\omega\varepsilon_0\varepsilon}\vec{H}_{-s}^{(e,z)}rot\,\vec{j}_l-\vec{E}_{-s}^{(e,z)}\sum_{s'}\left(\vec{H}_{s'}^{(\nabla)}C_{s'}\right)-\vec{H}_{-s}^{(e,z)}\sum_{s'>0}\vec{E}_{s'}^{(\nabla)}C_{s'}\right\}dS, \tag{19}$$

We transform the integrand in (19).

$$\begin{aligned}
&\left(\vec{H}_{-s}^{(e,z)}rot\,\vec{j}_l\right)=\vec{H}_{-s}^{(e,z)}rot\left(j_l\vec{e}_z\right)=\vec{H}_{-s}^{(e,z)}\left(\left[\nabla j_l\vec{e}_z\right]-j_l rot\,\vec{e}_z\right)=\vec{H}_{-s}^{(e,z)}\left[\nabla j_l\vec{e}_z\right]=-\left[\nabla j_l\vec{H}_{-s}^{(e,z)}\right]\vec{e}_z=\\
&-\vec{e}_z\left\{\left[\nabla j_l\vec{H}_{-s}^{(e,z)}\right]-j_l rot\left(\vec{H}_{-s}^{(e,z)}|_{g_n=const}\right)+j_l rot\left(\vec{H}_{-s}^{(e,z)}|_{g_n=const}\right)\right\}=\\
&=-\vec{e}_z\left\{rot\left(j_l\vec{H}_{-s}^{(e,z)}|_{g_n=const}\right)-j_l rot\left(\vec{H}_{-s}^{(e,z)}|_{g_n=const}\right)\right\}=-\vec{e}_z rot\left(j_l\vec{H}_{-s}^{(e,z)}|_{g_n=const}\right)+\vec{j}_l\left(-i\omega\varepsilon_0\varepsilon\vec{E}_{-s}^{(e,z)}-\gamma_{-s}^{(z)}\left[\vec{e}_z\vec{H}_{-s}^{(e,z)}\right]\right)=\\
&=-\vec{e}_z rot\left(j_l\vec{H}_{-s}^{(e,z)}|_{g_n=const}\right)-i\omega\varepsilon_0\varepsilon\vec{E}_{-s}^{(e,z)}\vec{j}_l-\gamma_{-s}^{(z)}\vec{e}_z\left[\vec{e}_z\vec{H}_{-s}^{(e,z)}\right]j_l=-\vec{e}_z rot\left(j_l\vec{H}_{-s}^{(e,z)}|_{g_n=const}\right)-i\omega\varepsilon_0\varepsilon\vec{E}_{-s}^{(e,z)}\vec{j}_l
\end{aligned}, \tag{20}$$

Taking into account that

$$\int\limits_{S_\perp^{(z)}(z)}rot\left(j_z\vec{H}_{-s}^{(e,z)}|_{g_n=const}\right)\vec{e}_z dS=\int\limits_{S_\perp^{(z)}(z)}rot\left(j_z\vec{H}_{-s}^{(e,z)}|_{g_n=const}\right)d\vec{S}=\oint j_z\vec{H}_{-s}^{(e,z)}|_{g_n=const}\,d\vec{l}=0,, \tag{21}$$

we get

$$N_s^{(e,z)}\left(\frac{dC_s}{d z}-\gamma_s^{(z)}C_s\right)=\int\limits_{S_\perp^{(z)}(z)}\left\{\vec{j}\,\vec{E}_{-s}^{(e,z)}-\sum_{s'}C_{s'}\left(\vec{E}_{-s}^{(e,z)}\vec{H}_{s'}^{(\nabla)}+\vec{H}_{-s}^{(e,z)}\vec{E}_{s'}^{(\nabla)}\right)\right\}dS. \tag{22}$$

It can be shown that

$$\int\limits_{S_\perp^{(z)}(z)}\left(\vec{E}_{-s}^{(e,z)}\vec{H}_{s'}^{(\nabla)}+\vec{H}_{-s}^{(e,z)}\vec{E}_{s'}^{(\nabla)}\right)dS=\frac{1}{2}\delta_{s,s'}\frac{dN_s^{(e,z)}}{dz}+N_s^{(e,z)}U_{s,s'}, \tag{23}$$

where

$$U_{s',s}=\frac{1}{2N_s^{(e,z)}}\sum_n\frac{dg_n^{(z)}}{dz}\int\limits_{S_\perp^{(z)}(z)}\left\{\left[\frac{\partial\vec{E}_{-s}^{(e,z)}}{\partial g_n^{(z)}}\vec{H}_{s'}^{(e,z)}\right]-\left[\vec{E}_{-s}^{(e,z)}\frac{\partial\vec{H}_{s'}^{(e,z)}}{\partial g_n^{(z)}}\right]+\left[\frac{\partial\vec{E}_{s'}^{(e,z)}}{\partial g_n^{(z)}}\vec{H}_{-s}^{(e,z)}\right]-\left[\vec{E}_{s'}^{(e,z)}\frac{\partial\vec{H}_{-s}^{(e,z)}}{\partial g_n^{(z)}}\right]\right\}\vec{e}_z dS. \tag{24}$$

Finally, we get

$$\frac{dC_s}{d z}-\gamma_s^{(e,z)}C_s+\frac{1}{2N_s^{(e,z)}}\frac{dN_s^{(e,z)}}{dz}C_s+\sum_{s'=-\infty}^{\infty}C_{s'}U_{s',s}^{(z)}=\frac{1}{N_s^{(e,z)}}\int\limits_{S_\perp^{(z)}}\vec{j}\vec{E}_{-s}^{(e,z)}dS, \tag{25}$$

The infinite system of coupled differential equations (25) is rigorous. For the periodic structured waveguide ($U_{s',s}^{(z)}=0$) we obtain the well-known system (see, for example, [1,2]). This system describes the amplitudes of the waves travelling to the right and left separately (normal mode form). To calculate the coupling function $U_{k',k}^{(z)}$, a fast code required that enables the determination of eigenvector values $\vec{E}_s^{(e)}\left(r,z,\{g_n\}\right),\vec{H}_s^{(e)}\left(r,z,\{g_n\}\right)$ and their derivatives for different sets of geometrical parameters.

Because $\vec{E}_s^{(e,z)}$ is a modification of the eigen vector $\vec{E}_s^{(e)}(r,z)$, which is a periodic function of $z$ with the period $D$ and can be represented as $\vec{E}_s^{(e)}(r,z)=\sum\limits_p\vec{E}_{s,p}^{(e)}(r)\exp\left(2\pi pz/D\right)$, we obtain a modified Floquet-Bloch decomposition

$$\vec{E}_s^{(z,e)}(r,z)=\sum_p\vec{E}_{s,p}^{(z,e)}(r,\left\{g_n^{(z)}(z)\right\})\exp\left(\frac{2\pi p}{D(z)}z\right), \tag{26}$$

In this representation the “period” $D(z)$ depends on the coordinate. For example, in the case of a disk-loaded waveguide (see Figure 1(a)) $D(z)=g_2^{(z)}(z)+g_4^{(z)}(z)$.

The results presented above demonstrate that the proposed new set of basis vector functions $\vec{E}_s^{(e,z)},\vec{H}_s^{(e,z)}$ can be used to represent electromagnetic fields in structured waveguides. Recall that these functions individually satisfy the boundary conditions, however, because they are not solutions of Maxwell's equations, we obtain a coupled system of differential equations for the amplitudes.

## 3. A NUMERICAL MODEL OF KUT SECTIONS

There are two main questions regarding the accuracy of the approach presented above. The first concerns the accuracy that can be achieved using new basis functions. The second concerns the possibility of reducing the infinitely coupled system (25) for the amplitudes $C_s$. To answer these questions, we compared the results obtained using the proposed approach with those obtained using a different model. We have a computer code [28,37,38] based on the modified integral coupling equations method (MICEM), which is effective for calculating the characteristics and field distribution of disk-loaded waveguides. Thus, we tested the validity of the proposed coupled-mode model using disk-loaded waveguides as an example. As a prototype of the waveguides, we used inhomogeneous accelerating structures developed at the NSC KIPT [39]. Four short non-uniform accelerating sections with a phase velocity $\beta_{ph} = 1$ and a phase shift per cell $\theta = 2\pi/3$ were developed and manufactured in the NSC KIPT. The operating frequency is $f =$ 2797 MHz. These sections consist of inhomogeneous disk-loaded waveguides (Figure 1(a)) and two couplers. Three of them (KUT1) have a piecewise uniform law of change of aperture radii in disks with a linear decrease in radii at the transition (Figure 2(1)), whereas in the fourth (KUT2), the radii of the apertures decrease linearly from the entrance (Figure 2(2)). Eash accelerating structure consists of 34 regular cells and two (input and output) coupler cells. The thickness of the discs and the length of the resonators were constant: $t_k = 0.4$ cm and $d_k = 3.1728$ cm, respectively.

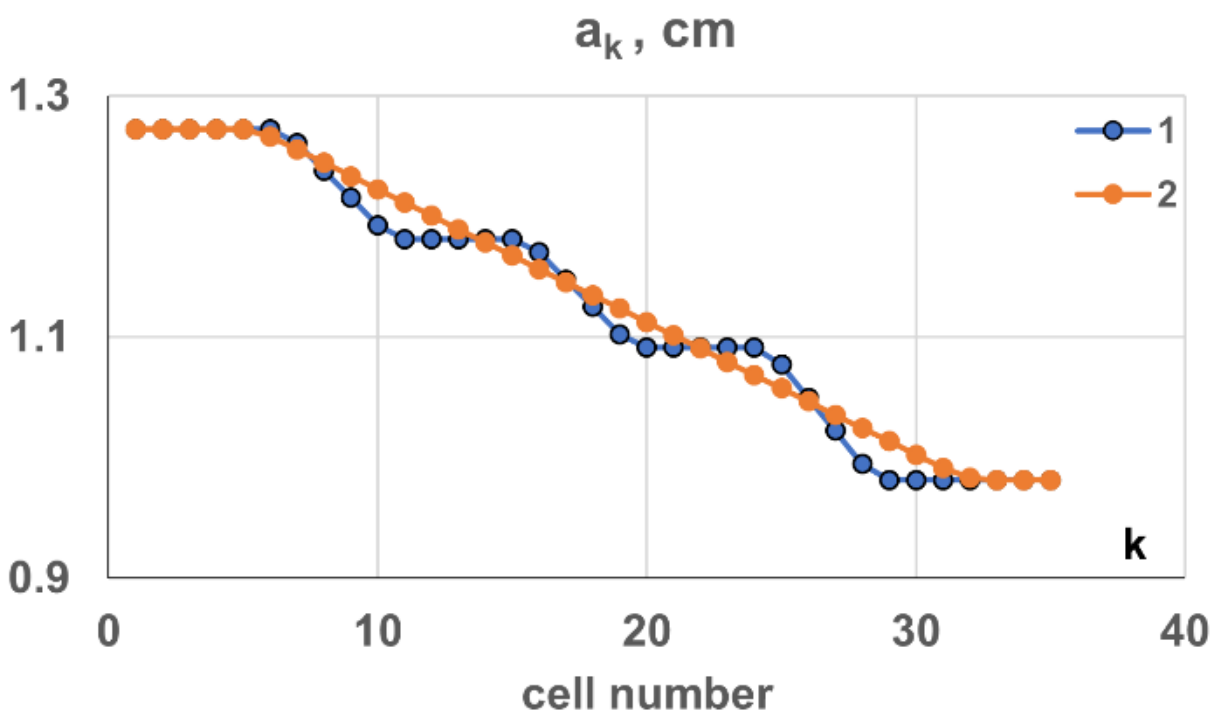

*Figure 2 Distributions of disk hole radii in the KUT1 section (1) and KUT2 section (2)*

A mathematical model for these sections was developed based on a modified coupling integral equations method.

In the MCIEM electric and magnetic fields in the q-region (the region 1 ($q=1$) is the region of the disk, the region 2 ($q=2$) is the region of resonators) of the $k$ cell are represented in the form of series [37]

$$E_r^{(k,q)} = \sum_m \left\{ B_{m,1}^{(k,q)} \exp\left(\chi_m^{(k,q)} \tilde{z}\right) + B_{m,2}^{(k,q)} \exp\left(-\chi_m^{(k,q)} \tilde{z}\right) \right\} J_1\left(\frac{\lambda_m}{b_{k,q}} r\right), \tag{27}$$

$$E_z^{(k,q)} = -\sum_m \frac{\lambda_m}{\chi_m^{(k,q)} b_{k,q}} \left\{ B_{m,1}^{(k,q)} \exp\left(\chi_m^{(k,q)} \tilde{z}\right) - B_{m,2}^{(k,q)} \exp\left(-\chi_m^{(k,q)} \tilde{z}\right) \right\} J_0\left(\frac{\lambda_m}{b_{k,q}} r\right), \tag{28}$$

$$H_\varphi^{(k,q)} = i \frac{\omega b_{k,q}}{c} \frac{1}{Z_0} \sum_m \frac{\varepsilon}{\chi_m^{(k,q)} b_{k,q}} \left\{ B_{m,1}^{(k,q)} \exp\left(\chi_m^{(k,q)} \tilde{z}\right) - B_{m,2}^{(k,q)} \exp\left(-\chi_m^{(k,q)} \tilde{z}\right) \right\} J_1\left(\frac{\lambda_m}{b_{k,q}} r\right), \tag{29}$$

where $\left(\chi_m^{(k,q)}\right)^2 = \left(\frac{\lambda_m}{b_{k,q}}\right)^2 - \left(\frac{\omega}{c}\right)^2 \varepsilon, \ \tilde{z} = z - z_{k,q}$.

In the waveguides electromagnetic energy dissipates in the walls. Taking dissipation into account is not simple task, especially for semi-analytical approaches. To simplify the task, we filled all waveguide segments with dielectrics using complex permittivity $\varepsilon = \varepsilon' + i\varepsilon'', \ \varepsilon'' > 0$. In this case we can use the same sets of functions as in the lossless task. For KUT sections we took $\varepsilon' = 1$ and $\varepsilon'' = 1.8 \ 10^{-4}$.

The coefficients $B_{m,1}^{(k,q)}, B_{m,2}^{(k,q)}$ are constant inside each region and are determined by equating the fields on the dividing surfaces. In addition to the standard division of the structured waveguide by the interfaces between the adjacent regions, we used additional interfaces in places where the electric field has the simplest transverse structure [28,37]. Moreover, the system of coupled integral equations is formulated for longitudinal electrical fields, in contrast to the standard approach, where the transverse electrical fields are unknowns. The final equations are a system of coupling matrix equations for the expansion coefficients of the longitudinal electric field at the additional interfaces. Knowing expansion coefficients, we can calculate $B_{m,1}^{(k,q)}, B_{m,2}^{(k,q)}$ and, therefore, the field distribution.

Such approach gives us a simple procedure for finding eigen vectors of homogeneous waveguides. Instead of solving the system of coupling matrix equations, we must solve the eigen matrix problem, find eigen values and matrix eigen vectors and for the selected eigen vector find coefficients $B_{m,1}^{(q,s)}, B_{m,2}^{(q,s)}$. For solving the eigen matrix problem we used IMSL Fortran Numeric Library Routine EVCCG.

The field distribution for the eigenwave is found using expressions (27)-(29), where $B_{m,1}^{(k,q)}, B_{m,2}^{(k,q)}$ are changed to $B_{m,1}^{(q,s)}, B_{m,2}^{(q,s)}$.

A similar method was used to calculate the coupling coefficients, $U_{1,1}, U_{-1,-1}, U_{-1,1}, U_{1,-1}$. The derivatives of $B_{m,1}^{(q,s)}, B_{m,2}^{(q,s)}$ with respect to geometrical parameters were numerically calculated.

Using the same approach to calculate the distributions of fields and eigenwaves makes it possible to reduce the influence of calculation errors on the results of assessing the accuracy of the decompositions (13) and (17).

We assumed that the couplers were tuned perfectly at the working frequency and used the open boundary conditions [38] which provides the correct way to describe the processes of powering the section from an external microwave source and outputting unused energy to the load without developing the methods of coupler description.

For non-uniform inhomogeneous disk-loaded waveguides, there is no procedure for selecting a set of resonator radii that creates a given phase distribution. Therefore, after the preliminary selection of the resonator dimensions, it is necessary to perform a tuning procedure that should provide the required electric field distribution. Today, two tuning methods are most commonly used: the phase Ph-method and the S-method. In the first method, the phase shifts between the resonators are tuned to the required values by a small change in the radii of the cavities (see, for example, [40]). In the second method the combinations of field meanings in some points of several cells are reduced to the desired values by the same actions [41]. In our model, we used the first method. The results of numerical tuning are shown in Figure 3.

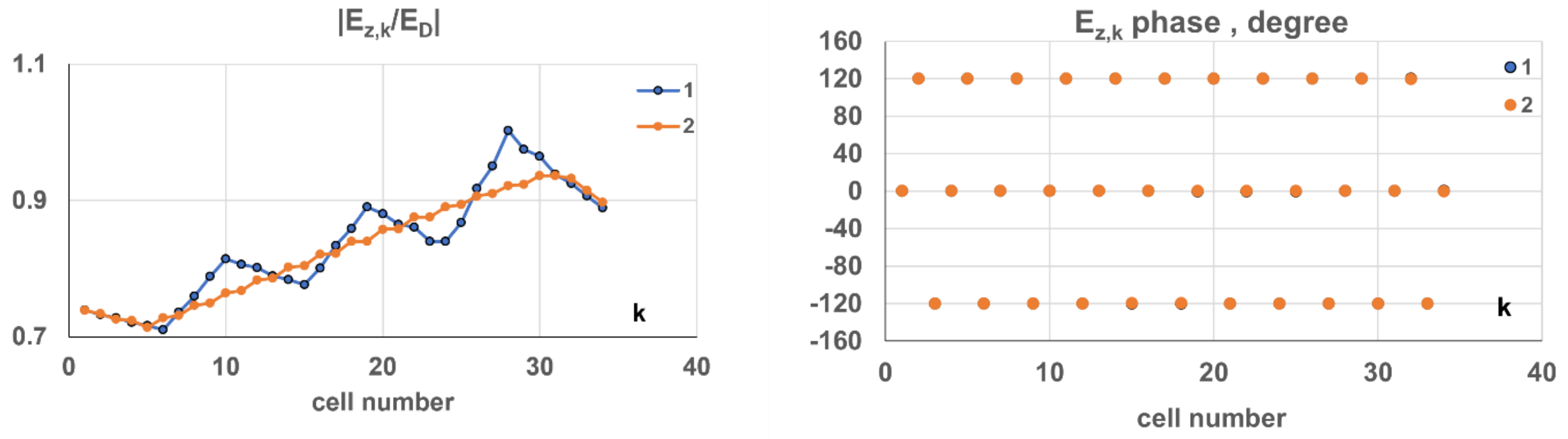

*Figure 3 Amplitude and phase of longitudinal electric field at the centers of resonators: 1 – KUT1 section, 2 – KUT2 section*

## 4. ACCURACY OF REPRESENTATION

### 4.1 Accuracy of representation using new basis functions

Suppose that we know the electromagnetic fields in a structured waveguide in the absence of charges and currents $\vec{E}(\vec{r}), \vec{H}(\vec{r})$. As shown above they can be represented in the form of series

$$\vec{H} = \sum_{s=-\infty}^{\infty} C_s \vec{H}_s^{(e,z)}, \tag{30}$$

$$\vec{E} = \sum_{s} C_s \vec{E}_s^{(e,z)}. \tag{31}$$

Multiplying (30) by $\vec{E}_{-s'}^{(e,z)}$ and (31) by $\vec{H}_{-s'}^{(e,z)}$, adding the resulting equations, integrating the result over the cross-section and using the orthogonality property, we can find the coefficients $C_s(z)$

$$C_s(z) = \frac{1}{N_s^{(e,z)}} \int\limits_{S_\perp^{(z)}(z)} \left( \left[ \vec{E} \vec{H}_{-s}^{(e,z)} \right] - \left[ \vec{E}_{-s}^{(e,z)} \vec{H} \right] \right) \vec{e}_z dS. \tag{32}$$

The operating frequency of the KUT sections ($f = 2797$ MHz) is in the first passband. There are difficulties in calculating the values of eigen vectors $\vec{E}_s^{(e)}, \vec{H}_s^{(e)}$ in stopbands (evanescent fields) with large (small) eigenvalues, therefore, we are interested in the possibility of using only two terms in the sums (30) and (31) ($s = 1$,-1), when we have a single-mode representation

$$\vec{E}_1(\vec{r}) = \vec{E}_1^{+}(\vec{r}) + \vec{E}_1^{-}(\vec{r}) = C_1(z) \vec{E}_1^{(e,z)}(\vec{r}) + C_{-1}(z) \vec{E}_{-1}^{(e,z)}(\vec{r}). \tag{33}$$

The calculation results show that the single-mode approximation (33) provides a good accuracy of representation of the field distribution in the sections under consideration. The relative error between the longitudinal electric field $E_z(r=0,z)$, calculated using the MICEM code, and the field of the single mode approach $E_{z,1}(r=0,z)$ is less than 0.4% for the KUT1 structure and 0.1% for the KUT2 structure.

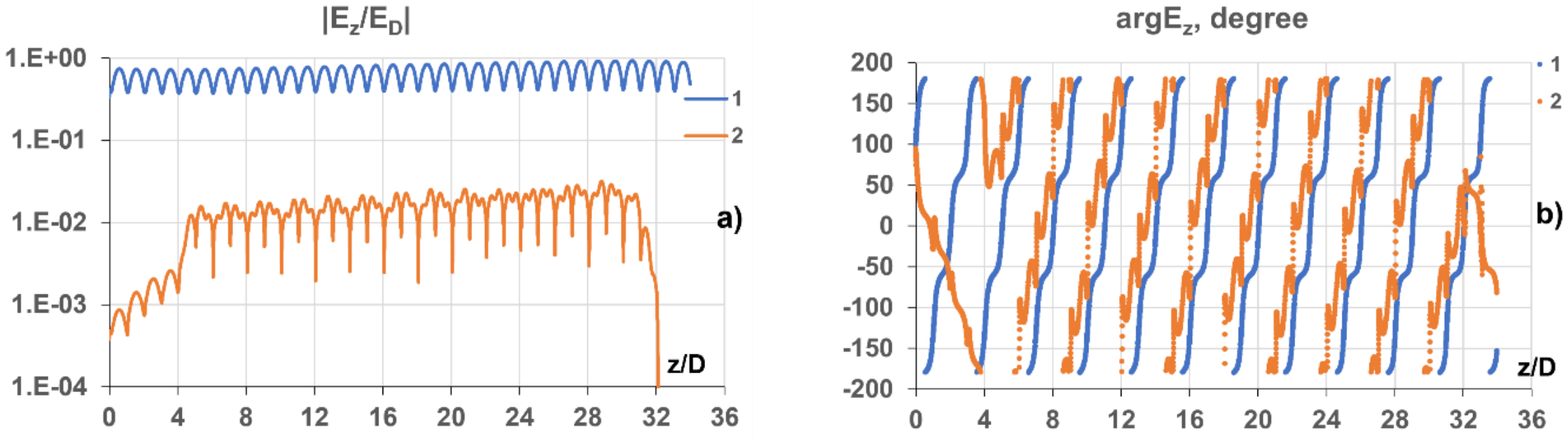

*Figure 4 Dependence of modulus of* $E_{1,z}^{+}(r=0,z)/E_D$ *(a-1),* $E_{1,z}^{-}(r=0,z)/E_D$ *(a)-2) and their arguments (b-1,b-2) on z-coordinate for the KUT2 section.* $E_D$ *is the amplitude of the right-travelling eigen wave at the waveguide entrance, here and everywhere below it equals 1MV/m.*

As shown in (33), the single mode field is divided into two components: the first is associated with the right travelling eigenwave and the second is associated with the left travelling eigenwave[3]. If we limit ourselves to only the first part of the field (single wave approximation), then the error increases significantly and for the inhomogeneities under consideration can reach 10% for the KUT1 structure and 5% for the KUT2 structure.

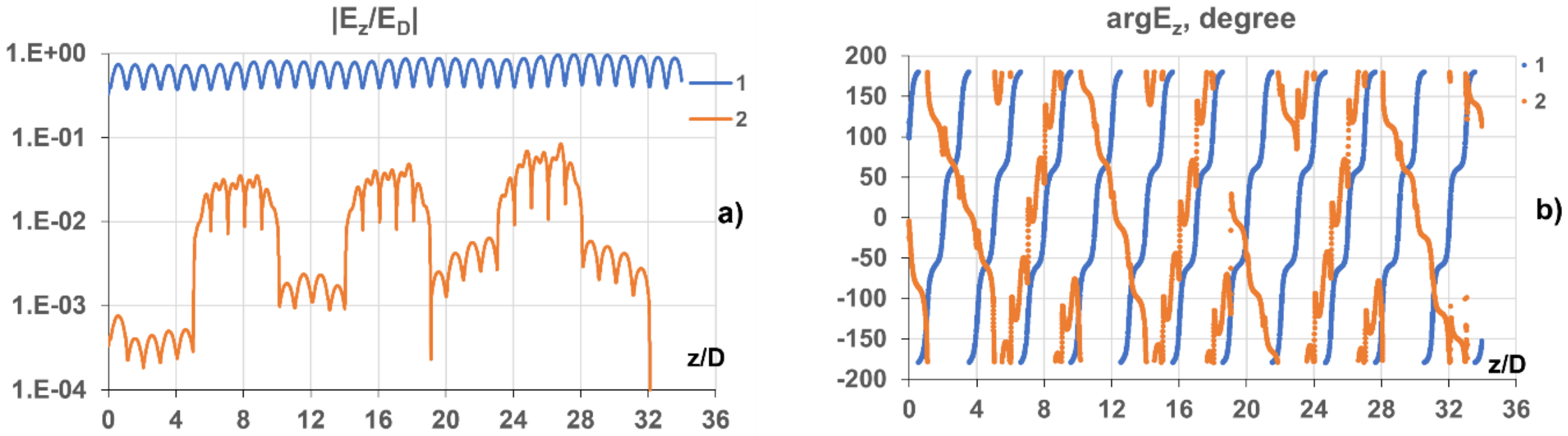

*Figure 5 Dependence of modulus of* $E_{1,z}^{+}(r=0,z)/E_D$ *(a-1),* $E_{1,z}^{-}(r=0,z)/E_D$ *(a)-2) and their arguments (b-1,b-2) on z-coordinate for the KUT1 section*

In single mode representation the field is the sum of two components: $\vec{E}_1^{+}(\vec{r})$ and $\vec{E}_1^{-}(\vec{r})$. From the calculated results it follows that the second component can play an important role in representing the field in the nonuniform waveguide. As shown in *Figure 4* and Figure 5, the first component $\vec{E}_1^{+}(\vec{r})$ is the nonuniform right-travelling eigenwave as its phase grows linearly with the z coordinate. However, owing to the coupling in the inhomogeneous waveguide, we can associate the $\vec{E}_1^{-}(\vec{r})$ field with the left-propagating eigenwave only in homogeneous regions (if any). Indeed, the phase decreases linearly with the z coordinate only in homogeneous regions (see Figure 5(b)). In inhomogeneous regions $\vec{E}_1^{-}(\vec{r})$ has a complex phase variation: non-monotonic in the resonator and strongly increasing throughout the disk (see *Figure 4*(b), Figure 5(b)). The amplitude of this field also exhibits complex behavior.

In many applications it is important to know the accuracy of the calculation of the energetic characteristics (density of energy and power flow). In single mode approximation we have

$$
\begin{aligned}
\overline{P} &== \frac{1}{2}\operatorname{Re}\int_S d\vec{S}\,\vec{E}_1\times\vec{H}_1^{*} = \frac{1}{2}\operatorname{Re}\int_S d\vec{S}\left(C_1\vec{E}_1^{(e,z)}+C_{-1}\vec{E}_{-1}^{(e,z)}\right)\times\left(C_1^{*}\vec{H}_1^{(e,z)*}+C_{-1}^{*}\vec{H}_{-1}^{(e,z)*}\right)= \\
&= \frac{1}{2}\operatorname{Re}\int_S d\vec{S}\left(|C_1|^2\,\vec{E}_1^{(e,z)}\times\vec{H}_1^{(e,z)*}+|C_{-1}|^2\,\vec{E}_{-1}^{(e,z)}\times\vec{H}_{-1}^{(e,z)*}+C_1C_{-1}^{*}\vec{E}_1^{(e,z)}\vec{H}_{-1}^{(e,z)*}+C_1^{*}C_{-1}\vec{E}_{-1}^{(e,z)}\vec{H}_1^{(e,z)*}\right)
\end{aligned}
\tag{34}
$$

[3] Sometimes they are called forward and backward waves. But these terms are more correctly used for waves with coinciding and opposite directions of phase and group velocities

Calculations show that for KUT sections using this formula yields a relative error to the MICEM code of less than 0.1%.

Thus, comparing the results of calculations based on the proposed approach with the results obtained on the basis of the MICEM code, we can conclude that the single-mode representation (33) can be a good approximation for some types of structured waveguides.

## 4.2 Truncation of a system of coupled differential equations

If the single-mode representation (33) provides a good accuracy, we can expect that the truncated system of coupled equations (25) will also provide a good description of the field distribution. In a single-mode approximation this system is reduced to two coupled equations

$$\frac{dC_{\pm 1}}{d\,z} \mp \gamma_1^{(e,z)} C_{\pm 1} + \frac{1}{2N_1^{(e,z)}} \frac{dN_1^{(e,z)}}{dz} C_{\pm 1} + \sum_{s'=-1,+1} C_{s'} U_{s',\pm 1}^{(z)} = 0. \tag{35}$$

Taking into account that $U_{-1,-1} = -U_{1,1}$ and introducing new functions $\tilde{C}_{\pm 1}$,

$$C_{\pm 1} = E_D \sqrt{\frac{N_1^{(e,z)}(0)}{N_1^{(e,z)}(z)}} \Gamma^{(\pm)}(z) \tilde{C}_{\pm 1}, \tag{36}$$

where

$$\Gamma^{(\pm)}(z) = \exp\left( \pm \int_0^z \left( \gamma_1^{(e,z)} - U_{1,1} \right) dz' \right), \tag{37}$$

the system (35) takes the form

$$\frac{d\tilde{C}_{\pm 1}}{dz} = -\Gamma^{(\mp)2} U_{\mp 1,\pm 1} \tilde{C}_{\mp 1}.. \tag{38}$$

The couplers on both sides of the accelerating section were modeled using homogeneous structured waveguides whose dimensions coincide with the dimensions of the start and end cells. In the left homogeneous waveguide, there is a right traveling wave with an amplitude of $E_D$ =1 MV/m (wave from an external source), however, in the right homogeneous waveguide, the left traveling wave is absent.

Boundaries conditions are formulated for the travelling wave section as follows:

$$\tilde{C}_1(z=0) = C_0 = 1, \tilde{C}_{-1}(z=L) = 0. \tag{39}$$

For the numerical analysis of the problem of wave propagation and scattering in inhomogeneous plane-layered media the finite difference method can be used (see, for example, [42,43]). We used a more accurate method based on the 4th order Runge-Kutta method [44,45].

The system (38) has two features. The first feature is the presence of an integral with a variable upper limit in the $\Gamma^{(\pm)}(z)$. To calculate this, we used Simpson’s formula. Second, because the thickness of the disks ($t_k$ =0.4 cm) and the length of the resonators ($d_k$ =2.28 cm) differ significantly it is advisable to use a mesh with variable steps. We chose the mesh $\{z_n\}$, $n = 1 \div N_D$, where the number of divisions of each region (disk, resonator) $N_D$ is constant. We usually took $N_D$ =60. To implement the Runge-Kutta method for each segment with a step $h_k$, it is necessary to divide the interval [$z_n, z_{n+1} = z_n + h_k$] into four equal parts and, using the Simpson’s formular, calculate the values of the integral and right parts at two points: $z = z_n + (z_{n+1} - z_n)/2$ and $z = z_{n+1}$.

The coupling functions $U_{\pm,\pm 1}, U_{\mp 1,\pm 1}$ depend on the values of the derivatives of the geometric functions $dg_n^{(z)}/dz$. For the disk-loaded waveguide under consideration, we have two geometric functions: one related to the radii of the disk apertures $g_1^{(z)}(z)$, and the second related to the radii of the resonators $g_2^{(z)}(z)$. The function $g_1^{(z)}$ is constant along the disk region and varies along the resonator region, the function $g_2^{(z)}$, on the contrary, varies along the disk region and is constant along the resonator region. Because the derivatives of the geometric functions are zero at the ends of each region, and the disk region is shorter than the resonator region, the most rapid changes in the coupling functions $U_{\pm,\pm 1}, U_{\mp 1,\pm 1}$ occur in the disk regions. This was confirmed by the calculations (see Figure 6). According to their definitions, the coupling functions $U_{\pm,\pm 1}, U_{\mp 1,\pm 1}$ are equal to zero in the homogeneous segments of the waveguide.

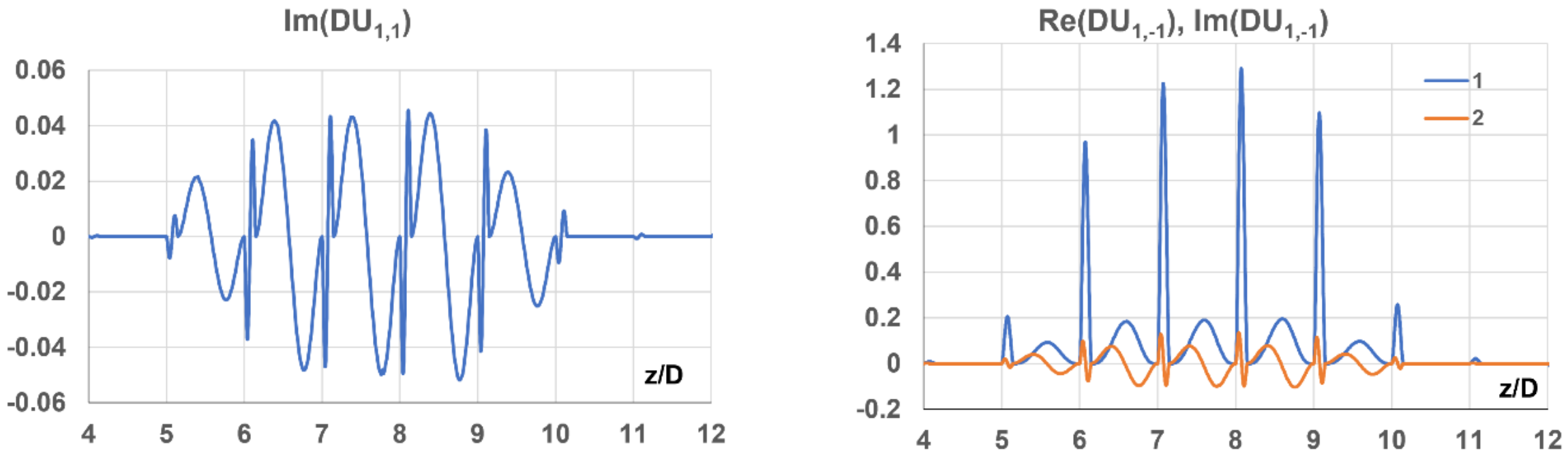

*Figure 6 Dependence of the coupling functions* $U_{1,1}, U_{1,-1}$ *(*$|\mathrm{Re}\,U_{1,1}| << |\mathrm{Im}\,U_{1,1}|$*)on the longitudinal coordinate* $z$ *for the KUT1 section between the two first homogeneous segments*

The resulting system of linear equations has the form (for more details, see [36], III Beam loading)

$$
\begin{aligned}
&-\alpha_{1,2}(1)R + \tilde{C}_{1,2} = \alpha_{1,1}(1)C_0, \\
&-\alpha_{2,2}(1)R + \tilde{C}_{2,2} = \alpha_{2,1}(1)C_0, \\
&\left.\begin{aligned}
&\alpha_{1,1}(n)\tilde{C}_{1,n} + \alpha_{1,2}(n)\tilde{C}_{2,n} - \tilde{C}_{1,n+1} = 0 \\
&\alpha_{2,1}(n)\tilde{C}_{1,n} + \alpha_{2,2}(n)\tilde{C}_{2,n} - \tilde{C}_{2,n+1} = 0
\end{aligned}\right\} n = 2,\ldots,N-2, \\
&\alpha_{1,1}(N-1)\tilde{C}_{1,N-1} + \alpha_{1,2}(N-1)\tilde{C}_{2,N-1} - T = 0, \\
&\alpha_{2,1}(N-1)\tilde{C}_{1,N-1} + \alpha_{2,2}(N-1)\tilde{C}_{2,N-1} = 0,
\end{aligned}
\tag{40}
$$

where $\tilde{C}_{1,n} = \tilde{C}_1(z_n)$, $\tilde{C}_{2,n} = \tilde{C}_2(z_n)$ and $\tilde{C}_{1,1} = C_0 = 1$, $\tilde{C}_{2,1} = R$, $\tilde{C}_{1,N} = T$, $\tilde{C}_{2,N} = 0$.

The system of equations (40) is sparce, therefore, to solve it we used a special numerical procedures LSLZG from the IMSL MATH LIBRARY.

The accuracy of the solutions of this equation was also assessed by comparing the field $E_{1,z}(z) = C_1 E_{1,z}^{(e,z)} + C_{-1} E_{-1,z}^{(e,z)}$ with the results calculated using the MCIEM code. The obtained results indicate that the calculation accuracy is the same as the accuracy of representation (33). The relative error in calculating the power flow was also less than 0.1%.

Thus, we can conclude that the single-mode equations (35) and their numerical realization (40) provide a good description of the structured waveguides under consideration.

### 4.3 Single wave approach

In the simplest approach we considered only one propagating wave (single-wave approach)

$$
\frac{dC_s}{d\,z} - \gamma_s^{(e,z)} C_s + \frac{1}{2N_s^{(e,z)}} \frac{dN_s^{(e,z)}}{dz} C_s = \frac{1}{N_s^{(e,z)}} \int\limits_{S_\perp^{(z)}} \vec{j}\vec{E}_{-s}^{(e,z)} dS, \tag{41}
$$

In this approach the electric field is represented as

$$
\vec{E}_1(\vec{r}) = \vec{E}_1^{+}(\vec{r}) = C_1(z)\vec{E}_1^{(e,z)}(\vec{r}).. \tag{42}
$$

Because the modified vector function $\vec{E}_1^{(e,z)}(\vec{r}) = \vec{E}_1^{(e,z)}\left(\vec{r}, \left\{g_n^{(z)}(z)\right\}\right)$ satisfies the boundary conditions, it follows that the total field $\vec{E}_1(\vec{r})$ also satisfies them.

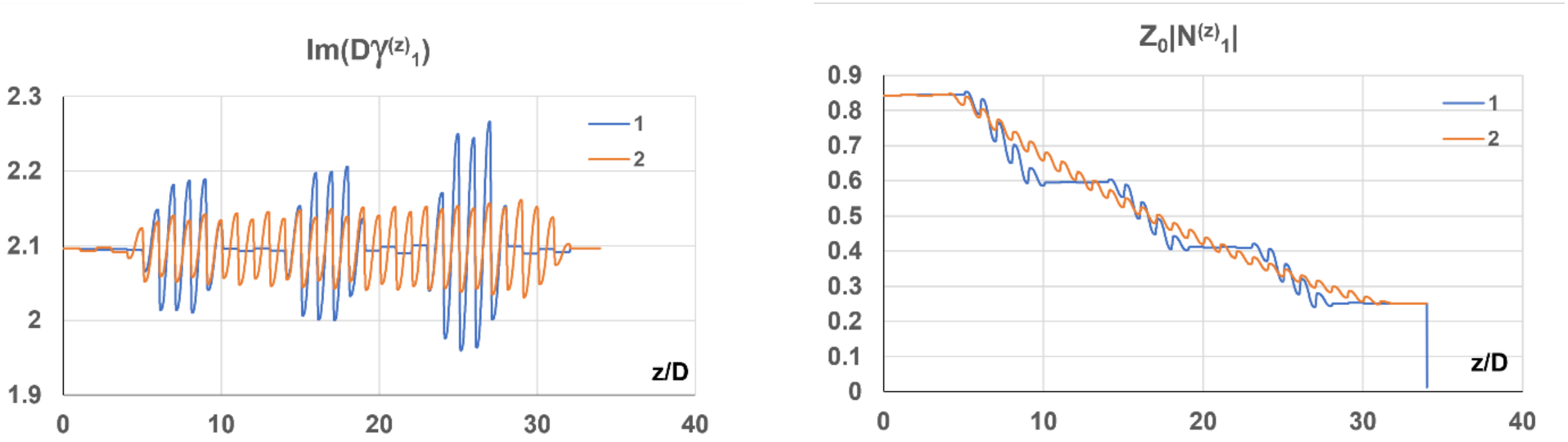

*Figure 7 Dependence of the functions* $\gamma_s^{(e,z)}, N_s^{(e,z)}$ *on z-coordinate, 1- KUT1 section, 2- KUT2 section*

The single-wave approach has been widely used to calculate the characteristics of non-periodic accelerating and other slow wave structures [18-23]. The equations used previously had the same form as the equation (41). However, the functions $\gamma_s^{(e,z)}, N_s^{(e,z)}$ and $\vec{E}_{-s}^{(e,z)}$ were not previously defined. They were chosen arbitrarily by associating the structured waveguide under consideration with some smooth waveguide. In our case they are defined by using the geometric functions. For KUT sections the dependences of the functions $\gamma_s^{(e,z)}$, $N_s^{(e,z)}$ on z-coordinate are presented in Figure 7.

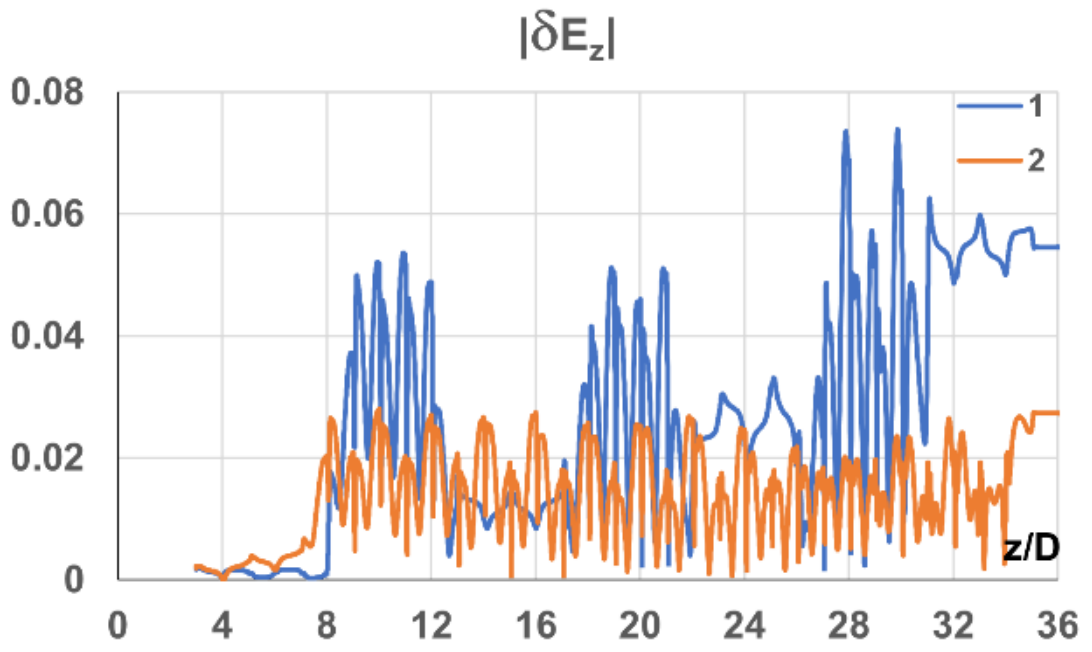

*Figure 8 Modulus of relative error of comparison of the logitudinal electric field with the amplidudes that are the solution of equation* (41) ( $\vec{j} = 0$ ) $E_{1,z}(z) = C_1 E_{1,z}^{(e,z)}$ *and the solution* $E_z$ *calculated using the MCIEM code:* $\delta E_z(z) = \left(E_{1,z} - E_z\right) / E_z$ *, 1- KUT1 section, 2- KUT2 section*

The accuracy of the field representation (42) using the solution of equation (41) is significantly lower (see Figure 8) than in the single-mode approach, especially for the KUT1 section which has large parameter gradients. The relative error in calculating the power flow is greater for the KUT1 section– up to 0.3%.

## 5. CONCLUSIONS

In this work a new generalization of the theory of coupled modes for structured waveguide is presented. Based on a set of eigenwaves of a homogeneous periodic waveguide, a new basis vector functions are introduced that take into account the non-periodicity of the waveguide. By representing the total field as the sum of these functions with unknown scalar coefficients, an infinitive system of coupled equations that determines the dependence of these coefficients on the longitudinal coordinate is obtained.

Numerical analysis showed that the single mode approximation, where the infinitive system of coupled equations is reduced to the two equations and the fields are represented as the sum of two components, one associated with the right travelling eigenwave, and the other with the left travelling eigenwave, is a good approach for describing structured waveguides with large gradients of geometrical parameters. The single wave approximation, where the fields are represented as a single component associated with the right travelling eigenwave, yields poorer accuracy.

The approach proposed in this study is more complex than that used previously [18-23]. The main difficulty lies in the need for a fast procedure for calculating not only the characteristics of the eigenmodes of a homogeneous waveguide, but also its field distribution. However, the approach allows for a tenfold increase in the accuracy.

Moreover, the proposed approach raises new questions regarding the definition of certain quantities, such as, for example, the group velocity, in complex waveguide systems.

## ACKNOWLEDGEMENTS

The author would like to thank David Reis and Valery Dolgashev for their support that led to this work.